%% file: main.tex
\documentclass{article}
\usepackage[main, final]{neurips_2026_vericode}
\usepackage{xcolor}
\usepackage{url}
\usepackage[T1]{fontenc}
\usepackage{graphicx}
\usepackage{booktabs}
\usepackage{microtype}
\usepackage{caption}
\usepackage{xspace}
\usepackage[hidelinks]{hyperref}
\hypersetup{pdftitle={The Price of Proof: A Pilot Study of API Cost and Verifier Acceptance in LLM Generation of Formally Verified Code},pdfauthor={Aditi Patodiya}}
\newcommand{\eg}{e.g.,\xspace}

\input{derived_numbers}
\input{manuscript_numbers}

\title{The Price of Proof: A Pilot Study of API Cost and Verifier
Acceptance in LLM Generation of Formally Verified Code}
\workshoptitle{AI for Verifiable Coding}
\author{Aditi Patodiya\\ \texttt{aditi.patodia31@gmail.com}}

\begin{document}
\maketitle

\begin{abstract}
Formal verification gives LLM-generated code something rare: machine-checked
evidence that the code satisfies a fixed specification. A family of
benchmarks now reports how often models earn that evidence. When
they report cost, it is usually a total bill, not the price of an accepted
function. We measure that price on a 30-task, difficulty-stratified pilot of
the vericoding benchmark's three verifier ecosystems (Dafny, Verus,
Lean~4), across seven hosted models and three prompting regimes, under
list-price token metering with every interval task-clustered. Three
findings order the spending. Showing the model the formal specification is
the cheapest intervention in the study: prompting from the natural-language
description alone almost never produced verifier-accepted Verus or Lean
code, and every apparent Lean success under that regime had silently
dropped the required theorem, a failure a spec-integrity audit catches and
acceptance rates alone do not. Verifier-feedback repair prices as a ladder
with a cheap top rung: the first repair round buys more acceptance per
dollar than all deeper rounds together. And the posted price list is an
unreliable guide to delivered cost: on the six Lean tasks both models
completed, the model listed at \ListPriceRatio$\times$ its sibling's
per-token rate delivered each accepted function \PairedCPARatio$\times$
cheaper, a gap carried by acceptance, all six accepted against two.
Separately, hidden reasoning tokens dominate billed output where
providers expose them, so the meter, not the menu, sets the bill. We propose cost
per verifier-accepted function, reasoning tokens included, as the quantity
benchmarks should report beside acceptance: it prices a repair round
against the acceptance it buys, and it ranks models in the order their
delivered dollars fall rather than the order the price list assigns.
\end{abstract}

\section{Introduction}

``Vibe coding'', accepting plausible model output on the strength of a
natural-language request, sits at one end of current practice. At the other
end is the proposal that generated code should ship with machine-checked
evidence of conformance to a fixed formal specification: Meyer argues that
AI-based software engineering must move from probable to provable
\citep{meyer2026provable}, and a family of benchmarks now measures whether
models can produce code a verifier accepts (\S\ref{sec:related}). Those
benchmarks report acceptance rates and, in some cases, a total bill. None
of those we review reports what an accepted function costs. This
paper supplies that quantity: cost per verifier-accepted function,
reasoning tokens included, priced at provider list rates and reported
alongside the acceptance rate a benchmark already publishes.

The deployment question is economic. Given a task, a target language, and a
budget, which model should run, and for how many repair iterations, before
the next attempt stops being worth its price? Verification changes the
economics of generation in ways pass@$k$ does not capture: the verifier
hands back ground truth against the fixed specification at no marginal
API cost, while repair loops
multiply token spend and reasoning models bill for tokens that never appear
in the transcript.

This paper reports the pilot stage of a two-stage study. On a stratified
30-task pilot of vericoding \citep{chiosa2026vericoding} we ran seven hosted
API models under three prompting regimes with token-metered accounting at
provider list prices: \CompletedN\ completed verification units and
\$\RecordedSpend\ of recorded spend, reconciled line by line in
Table~\ref{tab:ledger}. Every interval below comes from a stratified
task-clustered bootstrap (the two near-zero P0 cells, daggered where they
appear, use Wilson intervals), which accounts for the correlation between
units that share a specification instead of assuming it away. Four measurements carry the
argument. The formal-specification and feedback-repair regimes each raise
acceptance in all three languages, by margins whose task-clustered
intervals exclude zero (F1). On Lean a
premium model and its cheaper-listed sibling separate by a paired rate gap
of +66.7\,pp, and delivered cost per accepted function then ranks them
opposite to their posted prices (F3). The first repair iteration buys
acceptances \PFourTailPriceMultiple$\times$ cheaper than rounds 2--8
pooled (F4). Where providers report the figure, hidden reasoning tokens are the
large majority of billed output (F6). The pilot sizes these effects at 10
tasks per language, and the preregistered confirmatory study
(\S\ref{sec:discussion}) runs the same instrument over 870. Every dollar
below is reported in the unit we propose, which prices what an acceptance
rate leaves unpriced: which repair round still pays for itself, and which of
two models is the cheaper buy when the price list says the opposite.

\section{Study design}
\label{sec:design}

\paragraph{Benchmark and sampling.}
The vericoding benchmark \citep{chiosa2026vericoding} provides formal
specifications in Dafny \citep{leino2010dafny}, Verus (Rust)
\citep{lattuada2023verus}, and Lean~4 \citep{moura2021lean}. From its
QA-clean split (10{,}868 tasks; 10{,}481 after de-duplication) we drew a
seeded, stratified 900-task sample (300 per language); the pilot is a strict
30-task subset, 10 per language. Strata come from a \emph{2025 difficulty
prior}: per task, the mean success over the benchmark authors' 55{,}397-run
2025 campaign (9 models). Each language contributes three tasks per prior
tercile plus one task without 2025 coverage. For Lean and Verus
the prior mass sits near zero (73\% and 59\% of covered pool tasks have
prior exactly 0), so their hard/medium boundary is a random partition of
never-solved tasks; the analysis treats the continuous prior, not the
stratum label, as the covariate of record.

\paragraph{Regimes.}
The three regimes are ordered doses of the same information, what the model
is shown and then what the verifier says, with everything else held fixed.
\textbf{P0\_vibe} prompts with the task's natural-language description only
(no formal spec shown). \textbf{P1\_formal} prompts with the full formal
task (preamble, helpers, spec) to fill the implementation and proof holes,
one shot. \textbf{P4\_repair} adds to P1\_formal up to 8 repair rounds,
each feeding back the verifier's error output. The toolchain is pinned so
that a failed proof is attributable to the model rather than to version
drift. Verification uses Dafny
4.11.0, Verus (2025 arm64 build), and Lean 4.23.0-rc2 with Mathlib.
Temperature is 0 where the API accepts it (current Anthropic and OpenAI
reasoning models reject sampling parameters); the completion cap is 8{,}192
tokens per call, with one truncation retry at 24{,}576.

\paragraph{Models and prices.}
List price is the obvious predictor of cost per accepted function, and
Table~\ref{tab:models} gives the seven hosted models' rates (checked
against provider pricing pages at run time) so the reader can hold that
prediction against the results below, where on Lean it fails. In the prose
we shorten claude-opus-5, claude-sonnet-5, and deepseek-v4-flash to opus,
sonnet, and flash. Every dollar in this paper is token-metered: we record the
billed input, output, and reasoning tokens of each retained call and price them at
the provider's published list rate under that provider's rules
(reasoning/thinking tokens bill as output everywhere; Gemini reports
thoughts separately; DeepSeek cache-hit input bills at its discounted rate).
List prices are the basis throughout because they are public and independent
of our account's promotions, so another group pricing the same run would be
quoted the same rates. One promotion touched this study: sonnet ran
inside an introductory window priced at
\$\SonnetIntroIn/\$\SonnetIntroOut\ per 1M tokens against its list \$3/\$15,
so of the \$\RecordedSpend\ recorded here roughly \$\SonnetUninvoiced\ was
never invoiced to us. At invoiced rates sonnet's costs are
\SonnetInvoicedDiscountPct\% lower than the figures below, and the paired
opus--sonnet cost ratio on Lean (finding F3) is about
\PairedCPARatioInvoiced$\times$ rather than \PairedCPARatio$\times$; the
per-unit spend comparison there moves further in sonnet's favor, and no
other quantity in the paper is affected.
Anthropic/OpenAI prompt caching, which would discount the re-sent context
that dominates repair spend, was not enabled; the confirmatory stage enables
it.

\begin{table}[t]
\centering\small
\caption{Study models: list price (USD per 1M tokens) and pooled
verifier-acceptance rate per regime (P0: description-only prompt; P1: formal task, one shot; P4: P1 plus up to eight verifier-feedback repair rounds). Each cell pools one model's units
across the three languages ($n\!\le\!30$; the 18 lost units thin some
Claude cells); per-cell intervals are in the artifact tables. Prices are
list rates; sonnet's introductory window is treated in
\S\ref{sec:design}.}
\label{tab:models}
\begin{tabular}{lrrrrr}
\toprule
Model & \$ in & \$ out & P0 vibe & P1 formal & P4 repair \\
\midrule
claude-opus-5          & 5.00  & 25.00 & 20.7\% & 51.9\% & 80.0\% \\
gpt-5.5                & 5.00  & 30.00 & 10.0\% & 36.7\% & 70.0\% \\
claude-sonnet-5        & 3.00  & 15.00 & 13.8\% & 37.0\% & 64.0\% \\
gemini-3.1-pro-preview & 2.00  & 12.00 & 6.7\%  & 33.3\% & 63.3\% \\
gpt-5.4                & 2.50  & 15.00 & 6.7\%  & 36.7\% & 50.0\% \\
deepseek-v4-flash      & 0.14  & 0.28  & 10.0\% & 20.0\% & 46.7\% \\
deepseek-v4-pro        & 0.435 & 0.87  & 10.0\% & 30.0\% & 46.7\% \\
\bottomrule
\end{tabular}
\end{table}

\paragraph{Anti-cheat gate.}
Every generated section passes a cheat filter mirroring the benchmark
authors' checker (\eg \texttt{sorry}, \texttt{admit}, \texttt{axiom},
\texttt{\{:verify false\}}) before verification; prompts also forbid these.
The gate fired on 14 attempts; 7 units ended classified CHEAT. The
syntactic gate misses a subtler exploit: Lean spec theorems are
model-editable text, so a unit can ``verify'' while silently dropping the
required theorem. The harness therefore also enforces statement-level spec
preservation post hoc: every verifier-accepted unit is reassembled and its
fixed declarations are compared against the task's canonical statements,
with one equivalence admitted (anonymizing a hypothesis binder, which
leaves the proposition unchanged);
any unit whose fixed statements differ is reclassified as failed
(SPEC\_DROPPED). This caught 16 vacuous compiles, all Lean: all 12
apparent P0\_vibe successes, one P1 unit, and three P4 units whose repair
loops found the hole. One of the three had kept every required declaration
name while weakening the target proposition itself to \texttt{True}, the
failure mode that name-level checking cannot see and statement-level
comparison exists to catch. All reported numbers reflect the
reclassification.

\paragraph{Truncation vs.\ silence.}
Reasoning models can spend the whole completion budget on hidden thinking
and return empty text. The harness separates \textbf{TRUNCATED} (budget
exhausted, retried once) from \textbf{NO\_CODE} (the
model answered without code); the distinction matters for cost attribution
(F6).

\paragraph{Accounting and data hygiene.}
The route from planned units to the paper's denominator is a short funnel,
and no step of it consults an outcome.
Of the $30\times7\times3=630$ planned units, \CompletedN\ completed. The 18
lost units, all in the two Claude arms and concentrated in Lean, were
casualties of aborted runs; they are excluded from rates, with an
imputed-as-failure sensitivity in \S\ref{sec:discussion}. The 184
provider-infrastructure error lines carried no billed cost and are likewise
excluded. Nothing in the funnel is a quality judgment; the harness recorded each
fact before any verdict existed. A further \NoDescUnits\ completed units, the P0\_vibe cells of the
\NoDescTasks\ tasks that ship an empty natural-language description, carry
\$0.00 and zero tokens: the harness fails them deterministically before
dispatch. That leaves \DispatchedUnits\ completed units with at least one
model call; every recorded dollar and every model-attributed outcome comes
from those, and the nondispatched P0 units enter only their regime's
denominator. Table~\ref{tab:ledger} reconciles every unit and
dollar; P4\_repair accounts for \$113.96 (85.5\%) of the \$\RecordedSpend\
recorded. One convention prices the retries: a truncation retry logs one
record with the retry call's tokens and, from the second run onward, both
calls' dollars; a logging limitation left 331 first calls unpriced.
Charging each only its guaranteed output tokens raises recorded and
attributed spend to at least \$144.42 and \$102.15, an all-in \$0.68 and
a campaign \$0.48 per acceptance, and first repair stays 4.4$\times$
cheaper than rounds 2--8 pooled under that sensitivity (supplement); the
absolute per-acceptance levels are thus lower bounds, and the tables stay
in recorded dollars. That
concentration is the pilot's economics in one line: the
money lives in repair, which is why F4 prices the repair ladder rung by
rung.

\paragraph{The metric: cost per verifier-accepted function.}
The quantity this paper proposes is the dollar cost, at a named list price
and with reasoning tokens counted, of one function the verifier accepted.
Its boundary is the API meter: specification authoring, verifier compute,
orchestration, and human review all sit outside it, priced by whoever runs
the deployment. It resolves into three figures that differ in which spend they count, and we
keep them apart. Of 229 verifier-accepted units the spec audit reclassified
16, leaving \AcceptedN\ accepted. Those \AcceptedN\ units cost
\$\AcceptedOwnSpend\ on their own winning runs, \$\AcceptedOwnCostPerAcc\
apiece, a retrospective price: it assumes one already knows which attempt
will succeed, so nobody can buy at it in advance. The deployable figure
spreads the whole attributed bill for completed units,
\$\CompletedAttrSpend, across the \AcceptedN\ acceptances it bought:
\$\CostPerAccAttr\ per accepted function, since the failed attempts are part
of what it costs to find the successes. Counting aborted runs and superseded
retries as well gives \$\CostPerAccRecorded\ on the all-in recorded view. We
call the deployable figure the \emph{campaign price} of an accepted
function, quote it as the headline number, recommend it as the benchmark default,
and name the view wherever it changes.

\paragraph{Statistics.}
Units that share a task are correlated: they see the same specification and
description, and 11 tasks have no description at all, so intervals computed
as if units were independent are too narrow. Every 95\% interval here comes
instead from a stratified task-clustered bootstrap ($B{=}10{,}000$, fixed
seed): 10 tasks per language resampled with replacement, each drawn task
carrying its full model$\times$regime block and every recorded API line.
Point estimates are unchanged (the analysis script asserts it). Two cells
are degenerate under task resampling because success lives in at most one
cluster (Lean P0 0/68, Verus P0 1/70); we cite Wilson intervals there and
mark them. McNemar tests are exact, paired by task$\times$model.

\section{Results}
\label{sec:results}

\begin{figure}[t]
\begin{minipage}[b]{0.45\linewidth}
\centering
\includegraphics[width=\linewidth]{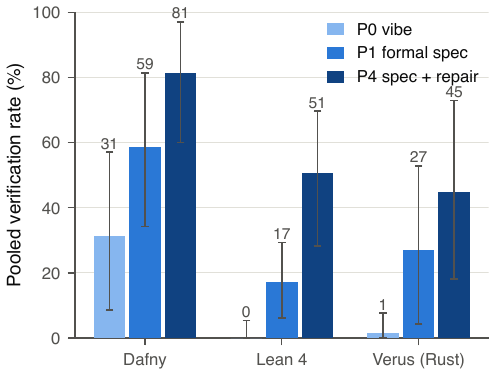}
\caption{Pooled verification rate by language and regime (whiskers:
task-clustered bootstrap 95\% CIs, matching Table~\ref{tab:regimes}; the
two degenerate P0 cells (Lean 0/68, Verus 1/70) show Wilson).
Specs beat description-only prompting; repair adds 17.6--33.6\,pp.}
\label{fig:regimes}
\end{minipage}\hfill
\begin{minipage}[b]{0.51\linewidth}
\centering\footnotesize
\setlength{\tabcolsep}{3pt}
\captionof{table}{Unit and dollar ledger. Recorded spend sums every
recorded line (infra retries, superseded and aborted runs; the unpriced
truncation first calls are treated in the text); attributed spend
counts only lines inside each completed unit's winning run.
\NoDescUnits\ of the completed units are the P0\_vibe cells of the
\NoDescTasks\ description-free tasks: they carry \$0.00 because they were
never dispatched to any provider, leaving \DispatchedUnits\ units with at
least one model call.}
\label{tab:ledger}
\begin{tabular}{lrrr}
\toprule
Stage & Units & Recorded \$ & Attributed \$ \\
\midrule
Planned ($30\times7\times3$) & 630 & -- & -- \\
Attempted & 630 & 133.23 & -- \\
Completed & 612 & 96.63 & 91.99 \\
\quad lost (aborted runs) & 18 & 36.60 & 0 \\
\quad superseded/retries & -- & 4.64 & 0 \\
Verifier-accepted & 229 & -- & 21.07 \\
\quad spec audit reclassified & $-16$ & -- & 1.19 \\
\textbf{Accepted} & \textbf{213} & -- & \textbf{19.88} \\
\bottomrule
\end{tabular}
\end{minipage}
\end{figure}

\medskip\noindent
\textbf{F1: Description-only prompting almost never produced accepted code
in the proof languages; specs and repair did.}
\NoDescTasks\ of the 30 tasks ship an empty natural-language description, so
their \NoDescUnits\ P0 units fail deterministically without a model call.
Conditioning on a description existing is therefore the right measure of
what description-only prompting can do, and that view gives 34.9\% on Dafny
(22/63, CI [10.2, 61.9]), 0\% on Lean (0/26, Wilson [0, 12.9]), 2.4\% on
Verus (1/42, Wilson [0.4, 12.3]). The same conditioning carries through
the first regime step: on description-present pairs both regimes
completed, P1\_formal reaches 55.6\% on Dafny (35/63; discordant pairs 14
to 1, exact $p=0.00098$), 15.4\% on Lean (4/26; 4 to 0, $p=0.125$), and
16.7\% on Verus (7/42; 6 to 0), so the regime ordering the pooled
figures report is not an artifact of the empty-description tasks. The all-units P0 rate is the one the
regime gains in Table~\ref{tab:regimes} are computed against: P1\_formal
and P4\_repair cover almost every unit (cells differ by at most three),
and the ten task clusters per language stay fixed across the contrast;
the two views differ by at most
\PZeroViewMaxGapPP\,pp. The Lean zero carries a specific meaning. All 12
apparent Lean P0 successes were vacuous compiles that had dropped the
required theorem (\S\ref{sec:design}), and the audit that caught them also
makes a Lean P0 success nearly impossible by construction: the P0 prompt
withholds the theorem statement, an accepted unit must contain it verbatim,
so the model would have to reconstruct the exact formal specification from
prose. Lean's zero is therefore a property of the regime's design as much as
a measurement of the models. Verus admits no such reading, since its
verifier consumes the fixed spec regardless of what the prompt shows, and
its 1/42 stands as measured.

\noindent
With the formal specification in the prompt the picture changes
(Figure~\ref{fig:regimes}), and Table~\ref{tab:regimes} carries the
numbers so the text can carry the point. Acceptance rises in every language once the spec is shown, and the
repair protocol, up to eight further calls each answered by the verifier,
raises it again; both steps' full-cell task-clustered intervals exclude
zero in every language. Paired by task$\times$model, the repair
step's exact McNemar tests reject at $p<10^{-3}$ in all three languages.
In the stricter frames, Dafny and Lean reject throughout; the Verus gain
stays directionally positive but concentrates in three of its ten tasks
(pair-complete interval [+0.0, +33.3], no resample negative; task-level
exact $p=0.25$). Pooled across languages the regimes order 11.1\%
$\rightarrow$ 34.8\% $\rightarrow$ 59.5\%, and repair never broke a P1
success. The specification step is also the cheap one: P1 bought its 48
additional acceptances over P0 for \$8.41 of additional recorded spend,
\$0.18 each (\$0.21 under the minimum-charge sensitivity), below even
the first repair round's \$0.43.

\begin{table}[t]
\centering
\caption{Acceptance by language and regime, with per-step gains.
Rates are \% (accepted/units); brackets are task-clustered bootstrap
95\% CIs (B=\BootstrapB). P0 appears in two views; the gain columns difference full-cell rates
over the same ten task clusters per language (cells differ by at most
three units; pair-complete sensitivity in the text); the
conditional column (desc.) sets aside the \NoDescUnits\ description-free
units, which never reach a model. The two views differ by at most
\PZeroViewMaxGapPP\,pp. Exact McNemar $p$ for P4 vs.\ P1:
Dafny $3.1\times10^{-5}$, Lean $9.5\times10^{-7}$, Verus
$9.8\times10^{-4}$.}
\label{tab:regimes}
\footnotesize
\setlength{\tabcolsep}{4pt}
\begin{tabular}{lcccccc}
\toprule
 & P0 (all) & P0 (desc.) & P1 & P4 & $\Delta$(P1$-$P0) & $\Delta$(P4$-$P1) \\
\midrule
Dafny & 31.4 (22/70) & 34.9 (22/63) & 58.6 (41/70) & 81.4 (57/70) & +27.1 [+10.0, +47.1] & +22.9 [+8.6, +38.6] \\
 & [8.6, 57.1] & [10.2, 61.9] & [34.3, 81.4] & [60.0, 97.1] & & \\
Lean & 0.0 (0/68) & 0.0 (0/26) & 17.2 (11/64) & 50.8 (32/63) & +17.2 [+6.2, +29.4] & +33.6 [+20.0, +46.9] \\
 & [0.0, 5.3]$^{\dagger}$ & [0.0, 12.9]$^{\dagger}$ & [6.2, 29.4] & [28.3, 69.7] & & \\
Verus & 1.4 (1/70) & 2.4 (1/42) & 27.1 (19/70) & 44.8 (30/67) & +25.7 [+4.3, +50.0] & +17.6 [+4.3, +34.2] \\
 & [0.3, 7.7]$^{\dagger}$ & [0.4, 12.3]$^{\dagger}$ & [4.3, 52.9] & [18.2, 72.9] & & \\
\midrule
Pooled & 11.1 (23/208) & -- & 34.8 (71/204) & 59.5 (119/200) & -- & -- \\
 & [3.4, 19.5] & & [22.8, 47.1] & [46.0, 72.5] & & \\
\bottomrule
\multicolumn{7}{l}{$^{\dagger}$Wilson interval; the clustered bootstrap
degenerates at or near zero acceptance.}
\end{tabular}
\end{table}

\medskip\noindent
\textbf{F2: Under repair, the Lean split is no longer out of reach.}
The 9 sampled Lean tasks with 2025 coverage averaged a 7.4\% solve rate in
the benchmark authors' campaign, which also ran the previous model
generation with the formal specification shown and verifier errors fed
back, typically for five attempts per task. That figure is the mean over
those nine tasks, not a benchmark-wide Lean rate, and it is the only 2025
baseline our sample licenses, so we read it as a distance marker. Under
P4\_repair the pooled Lean rate here
is \LeanPFourPct\% (\LeanPFourAcc/\LeanPFourN, [28.3, 69.7]); gpt-5.5
accepted 8/10 sampled tasks and
opus 6/6 completed units (6/10 under failure imputation). Specification
and feedback were common to both campaigns, so the distance bundles a
newer model generation, a larger repair budget (up to nine attempts here,
typically five there), and prompt and harness differences.
One-shot P1 stays hard (17.2\%, 11/64); Lean's gains come almost entirely
from repair, where Dafny is already at 58.6\% (41/70) one shot.

\begin{figure}[t]
\centering
\includegraphics[width=.85\linewidth]{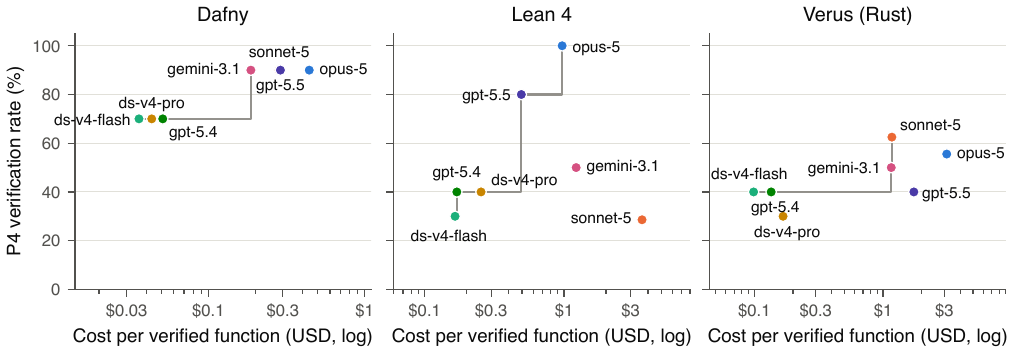}
\caption{The cost--quality frontier under P4\_repair: verification rate
vs.\ cost per accepted function (log; full-cell spend / accepted count),
per model and language. On Dafny cheap models sit on the frontier; on Lean
the premium model beats its sibling on both axes (full cells; the paired
contrast is in F3).}
\label{fig:pareto}
\end{figure}

\medskip\noindent
\textbf{F3: Cost per accepted function is language-dependent, and on Lean
its magnitude decoupled from the price list.}
Figure~\ref{fig:pareto} plots the frontier. On Lean P4\_repair,
opus accepted 6/6 completed units at \$0.97 per accepted function
while the nominally cheaper sonnet accepted 2/7 at \$3.63 (attributed
spend; counting every recorded dollar, aborted runs included, the two land
at \$2.35 and \$3.63 and the ordering holds). The
primary comparison pairs the \PairedN\ tasks both models completed, and the
price list makes a prediction about it. Opus lists at
\ListPriceRatio$\times$ sonnet's per-token rate on input and output alike,
so running it should have cost \ListPriceRatio$\times$ as much, yet per unit
attempted the two landed within \PairedUnitGapPct\% of each other,
\$\OpusPairedUnitCost\ for opus against \$\SonnetPairedUnitCost\ for sonnet,
so the ordering held while the magnitude collapsed. Sonnet matched opus's per-unit cost by taking \SonnetPairedAttempts\ attempts
on average to opus's \OpusPairedAttempts, mostly without converging: the
posted per-token gap stopped predicting delivered cost.

\noindent
The separation came from acceptance. Opus took \OpusPairedAcc/\PairedN\
against sonnet's \SonnetPairedAcc/\PairedN, a rate difference of +66.7\,pp
(CI [+25.0, +100.0]), and that gap carries the cost result: sonnet spent
\$\SonnetPairedCPA\ per accepted function (\$5.45 over 2 successes) against
opus's \$\OpusPairedCPA\ (\$5.81 over 6), a figure identical to opus's cost
per unit attempted because opus accepted every unit it completed. The ratio
is \PairedCPARatio$\times$ with CI [0.63,
8.72].\footnote{Computed over the \RatioReplicatesUsed\ of \BootstrapB\
replicates in which both models accept at least once (elsewhere the ratio
is undefined); the interval is conditional on that event and we read it
descriptively.} The interval spans parity and the McNemar $p$ on 4 discordant
pairs (all favoring opus) is 0.125, so the pilot sizes that ratio without
settling it. The full-cell ratio is 3.7$\times$ [1.01, 16.65], but it
compares different task sets, so the paired \PairedCPARatio$\times$ is the
primary number. Underneath the ratio, the rate gap is the steadier
quantity: imputing the lost units as failures gives 6/10 against 2/10
(+40.0\,pp, [+10.0, +70.0]), and its direction survives clustering under
both treatments.
That is the price-list inversion in one pair of numbers: the model quoted
at the premium rate was the cheaper purchase per delivered function.

\noindent
Lean is not the general story, though; each language prices its own winner.
On Dafny the ranking flips: flash reached 70\% (7/10) at \$0.036
per accepted, 12.3$\times$ cheaper than opus's \$0.44 at 90\%
(9/10), 20\,pp of rate for a 12$\times$ price gap, so no model is cheapest
everywhere.

\begin{figure}[t]
\centering
\includegraphics[width=.72\linewidth]{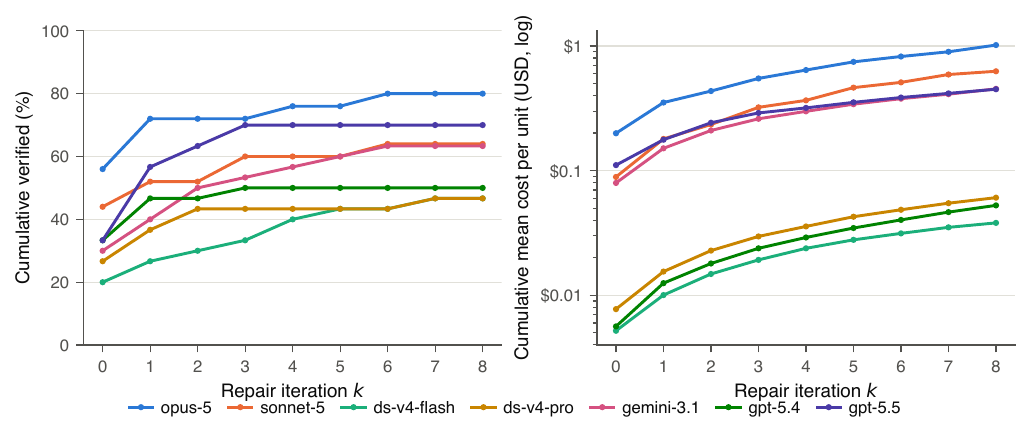}
\caption{Repair economics (P4\_repair, pooled per model): cumulative
verification rate (left) and mean cost per unit (right, log) by iteration
$k$. Acceptance keeps rising to the cap while cost climbs faster than it
does: a marginal acceptance costs \$\PFourCostPerAccKOne\ at $k{=}1$ and
\$\PFourCostPerAccTail\ across $k{=}2$ to $k{=}8$.}
\label{fig:repair}
\end{figure}

\medskip\noindent
\textbf{F4: The first repair iteration bought acceptances
\PFourTailPriceMultiple$\times$ cheaper than rounds 2--8 pooled.}
The ladder's economics read most plainly as marginal prices: what one more
round of verifier feedback buys, and at what rate. Pooled over all \PFourUnits\ P4 units (Figure~\ref{fig:repair}),
\PFourHazardKZero\% accept on the first call
(\PFourAcceptedKZero/\PFourUnits, [21.4, 46.5]) and the first repair adds
+12.5\,pp ([+7.4, +17.9]), taking cumulative acceptance to
\PFourCumAcceptKOnePct\%. Repair keeps paying after that: iterations 2--8
add a further +13.0\,pp, and the ladder is still converting units at
$k{=}7$. On attributed spend, the price rises as the ladder descends:
the \PFourAcceptedKOne\
acceptances bought at $k{=}1$ cost \$\PFourSpendKOne\ in total,
\$\PFourCostPerAccKOne\
each; the \PFourAcceptedTail\ bought across $k{=}2$ to $k{=}8$ cost
\$\PFourSpendTail, or \$\PFourCostPerAccTail\ each,
\PFourTailPriceMultiple$\times$ the first-repair price.\footnote{The
marginal price at $k{=}1$, \$\PFourCostPerAccKOne, coincides numerically
with the campaign price of an accepted function in \S\ref{sec:design}. The
two are different quantities over different denominators: the marginal price
buys one more acceptance at a given repair depth, while the campaign price
spreads the whole attributed bill over every acceptance the study bought.}
Depth keeps converting; its price per conversion climbs. The
at-risk hazard, the share of units still unverified on entering a depth
that go on to clear it at that depth,
traces the same shape: \PFourHazardKZero\% at $k{=}0$, \PFourHazardKOne\% at
$k{=}1$, \PFourHazardKTwo\% at $k{=}2$, and never above
\PFourHazardMaxFromFour\% from $k{=}4$ on. About
\PFourKOneShareOfGain\% of everything repair ever delivers arrives in its
first iteration; the remainder is spread thinly over the seven that follow.

\noindent
The dollars run the other way: \PFourNeverVerified\ of the \PFourUnits\ P4
units (\PFourNeverVerifiedPct\%) never verified, and they absorbed
\$\PFourNeverVerifiedSpend\ of the \$\PFourAttributedSpend\ attributed to
P4, so \PFourNeverVerifiedSpendPct\% of repair spending bought nothing.
\PFourCapped\ of those \PFourNeverVerified\ ran the ladder to the cap at
\PFourAttempts\ attempts each, for \$\PFourCappedSpend\ between them; the
remaining three stopped early because the spec audit reclassified an
apparent success. The most expensive single unit, opus on a Verus task,
spent \$5.27 over \PFourAttempts\ attempts and failed. These are aggregate
marginal economics; whether to stop a given unit at $k{=}2$ depends on its
error class (F5) and on its model's convergence behavior, which the
preregistered study's stopping hypotheses test (\S\ref{sec:discussion}).
Priced as a ladder, repair has a cheap top rung and an expensive bottom.

\medskip\noindent
\textbf{F5: Syntax is the largest failure class, and syntax is where the
repair rounds go.}
A unit that never reached a model cannot carry a model-attributable failure
class, so the denominator here is the \FinalFailuresNoDesc\ final failures
that reflect a model attempt, with the \NoDescFail\ description-free units
counted separately. On that denominator the syntax class (TYPE\_OR\_SYNTAX)
is the largest final-failure class in all three languages:
\SynDafnyFail/\FailDafnyN\ on Dafny, \SynLeanFail/\FailLeanN\ on Lean,
\SynVerusFail/\FailVerusN\ on Verus, and \SynPooledFail\ of
\FinalFailuresNoDesc\ pooled (\SynPooledFailPct\%). Folding the
description-free units back in makes NO\_DESCRIPTION Lean's largest class
(\LeanNoDescFail\ against \LeanSynFail), which reports on the benchmark's
metadata rather than on any model.

\noindent
Repair rounds land in the same class. Counting rounds rather than units,
TYPE\_OR\_SYNTAX drew \SynHits\ non-final hits spread over \SynUnits\
distinct units, more than any other class. These are round-weighted counts,
so a unit that hits a class five times contributes five, and no interval
accompanies them, since a round is not the unit the task-clustered bootstrap
resamples. \SynHitsRec\ of those
rounds (\SynHitsRecPct\%) occurred inside units that were eventually
accepted, and \SynUnitsRec\ of the \SynUnits\ units themselves
(\SynUnitsRecPct\%) were eventually accepted. Verus syntax repair is the
study's largest single sink: \VerusSynHits\ repair rounds, more than any
other class-and-language cell of the \RepairRounds\ recorded, of which
\VerusSynRec\ (\VerusSynRecPct\%) sat in units that were eventually
accepted and exactly \VerusSynNextCall\ were followed directly by an
accepting call. On Verus, handing a syntax error back to the model bought
nothing on the next turn, not once.

\noindent
Grouped into families the contrast carries across languages, as an ordering
of where repair effort lands rather than a price on it. Taking syntax
as \{TYPE\_OR\_SYNTAX, TRUNCATED, NO\_CODE\} and semantic as
\{ASSERTION, POSTCONDITION, PRECONDITION, INVARIANT, DECREASES\}, semantic
rounds sit inside eventually-accepted units more often than syntax rounds in
every language: \SemDafnyRecPct\% against \SynDafnyRecPct\% on Dafny,
\SemLeanRecPct\% against \SynLeanRecPct\% on Lean, and \SemVerusRecPct\%
against \SynVerusRecPct\% on Verus. The operational reading, which the
confirmatory stage's routing arms are built to test, is to iterate on
semantic errors and to resample or reroute on syntax errors.

\medskip\noindent
\textbf{F6: Hidden reasoning tokens are a first-class cost and reliability
driver.}
Four models report reasoning tokens separately. Token-weighted, reasoning
is 85.6\% [82.0, 89.4] of billed output for gpt-5.5, 96.7\% [95.3, 97.7]
for deepseek-v4-pro, 96.8\% [96.3, 97.3] for gemini-3.1-pro-preview, and
99.8\% [99.6, 99.8] for flash, whose visible text is
\FlashVisiblePct\% of its output tokens. (Claude bills thinking inside
output tokens without reporting it; gpt-5.4 reported zero.) Those shares are
dollars as much as tokens: reasoning bills at the output rate, the higher
rate at every provider in Table~\ref{tab:models}, so for these four models a reasoning fraction that
never falls below 85.6\% sets the price of their output contribution to the
\$\RecordedSpend\ ledger. A harness that
meters only visible completion text understates billed output by
\GptFiveFiveFactor$\times$ for gpt-5.5 and by \FlashFactor$\times$ for
deepseek-v4-flash, and misreads the fallout as
model incapability: models spent the whole budget thinking and returned
truncated text on 277 attempts (and no code at all on four more), and 47
of \CompletedN\ units (7.7\%) ended TRUNCATED.

\section{Related work}
\label{sec:related}

Three literatures border this study. Benchmarks for verified code generation matured quickly: DafnyBench
\citep{loughridge2024dafnybench} and the Dafny synthesis study of
\citet{misu2024dafny} established single-verifier evaluation, Verina paired
Lean tasks with machine-checkable specifications \citep{ye2025verina},
vericoding, from which we sample, spans Dafny, Verus, and Lean at 12{,}504
specifications \citep{chiosa2026vericoding}, and AlgoVeri and VeriContest
extend coverage to classical algorithms and contest problems
\citep{zhao2026algoveri,xie2026vericontest}. All of these report acceptance
rates, and some also give a cost. Verina and VeriContest list a total API
cost per model, DafnyBench gives an upper estimate for a full run, and the
vericoding report states its overall spend. We found no cost per accepted
function in any of them.

The mechanisms the arms here instantiate come from work on verifier-guided
generation. Clover cross-checks code, specification, and documentation
\citep{sun2023clover}; VerMCTS and AlphaVerus place the verifier inside a
search loop \citep{brandfonbrener2024vermcts,aggarwal2024alphaverus};
AutoVerus and APOLLO build multi-stage repair pipelines for Verus and Lean
\citep{yang2025autoverus,ospanov2025apollo}. Baldur repairs whole proofs
\citep{first2023baldur}, and Re:Form trains the loop itself with
reinforcement learning \citep{yan2026reform}. These papers establish that
verifier feedback helps. Whether it is worth its compute is a separate
question, and \citet{olausson2024selfrepair} put it sharply for ordinary
code generation: once self-repair is charged against compute-matched
resampling, much of its apparent advantage is paid for rather than earned.
F4 runs that accounting with a verifier in place of a test suite and asks
the question those papers leave open: at which iteration the marginal
feedback dollar stops paying.

Budget-aware inference has mostly been studied where quality is graded by
tests or judges. FrugalGPT cascades cheap models before expensive ones
\citep{chen2023frugalgpt}, RouteLLM learns routing from preference data
\citep{ong2024routellm}, repeated sampling and compute-optimal test-time
scaling trade attempts for accuracy
\citep{brown2024monkeys,snell2024testtime}, and SWE-Effi scores software
agents under explicit resource limits \citep{fan2025sweeffi}. Cost-of-Pass
makes the economic view the metric itself, charging a model for the expected
spend of reaching one correct answer rather than for its accuracy
\citep{erol2025costofpass}. A verifier changes that trade in both
directions: acceptance becomes ground truth against the fixed
specification that costs nothing extra to check, while reasoning tokens are billed without ever appearing in the
transcript (F6). Cost-of-Pass is the closest antecedent to the metric we
propose, and \citet{olausson2024selfrepair} to F4's accounting; neither is
applied to a verifier, and neither separately exposes and audits the
reasoning-token share of the bill. Closest on this benchmark,
\citet{yao2026treesearch} runs agent-guided tree search on the same Lean
split and reports pass rates scaling with call budget through $K{=}50$;
that work scales the budget and reports tokens and total list-price cost
per model, while we price each call and audit what the bill buys.
\citet{tan2026automating} reports cost per solve for several search
set-ups of one model on Lean. No prior study we know of joins
token-metered cost per verifier-accepted function at list prices,
stratified by language, to all three verifier ecosystems under matched
prompting and repair arms.

\section{Discussion and limitations}
\label{sec:discussion}

Read as one price list, the cost findings point the same way. The cheapest
intervention in the study is not a model at all: showing the formal
specification lifted pooled acceptance from 11.1\% to 34.8\% before a single
repair dollar was spent (F1). The cheapest acceptance is the first repair
round, at a marginal \$\PFourCostPerAccKOne\ against \$\PFourCostPerAccTail\
for the depths beneath it, while \PFourNeverVerifiedSpendPct\% of all repair
spending went to units that never verified (F4). No model is cheapest
everywhere, since deepseek-v4-flash delivered Dafny 12.3$\times$ cheaper per
success than claude-opus-5, and on Lean the premium model was the cheaper
buy per accepted function (F3). The posted price list is an unreliable guide
to any of this, because between 85.6\% and 99.8\% of billed output is
reasoning text that never appears in the transcript (F6), so metering the
visible text alone understates billed output by up to \FlashFactor$\times$.
Each of those is a fact about a purchase, not about a model in the
abstract, and the two subsections below argue what follows from them for
the people who run benchmarks and the people who spend the budgets.

\paragraph{Implications for research and benchmark design.}
An acceptance rate expresses none of the four facts above, yet the runs
that produce it already contain everything needed to express them. A
benchmark that logs per-call billed tokens, reasoning included, and prices
them at a named list rate can report cost per verifier-accepted function
beside every acceptance number it publishes, from the runs it already
performs and at no additional run cost. Two design rules follow from the
audit findings rather than from the cost curves. First, a syntactic
anti-cheat filter is not sufficient wherever specifications are
model-editable text: without statement-level spec preservation, acceptance
under description-only prompting measured theorem deletion here, not
correctness, and nothing in the verifier's exit code distinguishes the
two. Second, a harness that meters only visible completion text will
systematically misread reasoning-heavy models, booking what is an
accounting artifact as model incapability; billed token counts are the
only reliable basis for cost. Priced runs also change what is researchable:
once every attempt carries a dollar figure, routing and budgeting become
policy questions with measurable objectives.
The next stage is preregistered in exactly that shape. Its registration
was frozen before any of its data existed and fixes in advance four
hypotheses, hashed held-out splits over the 870-task confirmatory pool,
and the run window (August 18--25, 2026), on this same harness with prompt caching enabled: a
learned budget-aware routing policy against a strongest-fixed-model
baseline, verifier diagnostics against budget-matched resampling at equal
spend, language-dependent model quality, and diminishing returns to repair
depth \citep{patodiya2026prereg}.

\paragraph{Implications for practice.}
A team buying verified code under a fixed budget can order its purchases
off these curves. Specifications come first: showing the model the formal
task was the cheapest intervention measured, lifting acceptance before any
repair dollar was spent, and every one of the seven models accepted more
with the specification than without it. One repair round comes before a
second: the first round is the cheapest acceptance on the menu, and at the
measured marginal prices a dollar spent on first repair rounds buys
several times the acceptance that the same dollar buys at the depths below
it, which is the arithmetic a budget planner needs. Model choice is a per-language decision, made on
delivered cost per accepted function rather than on the rate card; the
rate card inverted the right answer on Lean, and on Dafny an opus-by-default
choice would have paid 12$\times$ more per accepted function than flash. Budget risk concentrates in units
that never verify, which absorbed \PFourNeverVerifiedSpendPct\% of all
repair spending here, so a stop rule matters as much as a model choice,
and the depth curves are where to set it. And where a
provider runs an introductory pricing window, compare invoiced rather
than list costs before drawing any efficiency conclusion; the ordering of
findings here survives that correction, but the magnitudes move. Finally,
an acceptance-only leaderboard is a poor purchasing guide on its own: across
the seven models acceptance under repair spans under twofold while cost per
accepted function spans over fifteenfold, and the
ranking that matters to a budget is the one denominated in dollars per
accepted function.

\textbf{Pilot scale.} With 10 tasks per language the clustered intervals
are wide (Verus P4 spans 55 points), and clustering moved some endpoints by
as much as 16\,pp against the unit-level Wilson intervals. The paper
therefore leans on contrasts whose intervals exclude zero (the regime
deltas in F1, the paired rate gap in F3, the $k{=}1$ marginal in F4) and
treats magnitudes, including F3's cost ratio, as provisional.
\textbf{Missing units.} The 18 lost units sit in the Claude arms. Imputing
all of them as failures moves pooled rates by at most 2.8\,pp (P4 59.5\%,
119/200, $\rightarrow$ 56.7\%, 119/210), reads the Lean P4 rate as
\LeanPFourImputedPct\% rather than \LeanPFourPct\% once its \LeanPFourLost\
lost units count as failures, and shrinks but does not reverse F3's rate
gap. Lost units carry no attributed spend (their aborted runs'
\$36.60 sits in the ledger's overhead rows), so imputation leaves cost per
accepted unchanged, though opus's \$0.97 is then a lower bound because its
lost Lean tasks are the hardest. \textbf{What acceptance means here.} An
accepted unit is machine-checked evidence that the code satisfies the
task's fixed specification, no more: it does not certify that the spec
captures intent, and costs exclude verification compute.
\textbf{Generality.} One benchmark, one harness, list prices at one point
in time. Contamination of 2025-era tasks cannot be excluded, and the 2025
prior cannot separate capability growth from training exposure to
vericoding itself, so F2 is a statement about this benchmark's frontier,
not about models in general. The Lean/Verus difficulty prior is degenerate
at zero for most covered tasks, which leaves their ``hard'' strata
unordered. Lean spec preservation is enforced post hoc in the pilot
(\S\ref{sec:design}); the confirmatory harness re-emits the fixed theorem
statements from the task record and accepts only proof bodies.

\section{Conclusion}

On this pilot, cost per accepted function varied far more than acceptance
did: frontier hosted models accepted most Dafny tasks and,
with repair, a majority of the completed Lean units (\LeanPFourPct\%,
\LeanPFourAcc/\LeanPFourN), while per-cell cost spanned
two orders of magnitude. Three patterns in that price list decide
how the money is spent. Model
choice should depend on language; deepseek-v4-flash delivered Dafny at
12$\times$ lower cost per success, while on six paired Lean tasks, delivered cost came apart
from the posted price list and the premium model was both the better and the
cheaper buy per accepted function. Repair should
be bought at the front: the first iteration returned about
\PFourKOneShareOfGain\% of everything repair delivered, at
\$\PFourCostPerAccKOne\ per marginal acceptance against
\$\PFourCostPerAccTail\ for the depths after it, and
\PFourNeverVerifiedSpendPct\% of all repair dollars went to units that
never verified at all. And specifications were the cheapest intervention of all, doubling
acceptance on description-present tasks before any repair dollar was spent. We propose cost
per verifier-accepted function, reasoning tokens included, as a metric
benchmarks should report alongside acceptance. Reporting it asks for little a benchmark does not already hold: billed
tokens per call, attributed to units, priced at the provider's named list
rate, divided by the units the verifier accepted. An acceptance rate says who won; the cost metric adds
what winning cost, and on this pilot that addition reordered the buy on
Lean and repriced the repair ladder rung by rung.

\section*{Data availability}
The raw attempt-level records, the audited tables, and the offline
pipeline that regenerates every table, interval, figure, and number in
this paper ship as this paper's supplementary archive on OpenReview
(\url{https://openreview.net/forum?id=0mmUJ6PiiJ}). The
collection harness, the frozen task splits, and the confirmatory-stage
corpus are deposited as ProofSpend, version 1.1
(\url{https://doi.org/10.5281/zenodo.23827927}); the frozen
preregistration of the confirmatory stage is at
\url{https://doi.org/10.5281/zenodo.21897887}.

\begin{ack}
This work received no third-party funding; API costs were paid from the
author's own provider accounts, and the author declares no competing
interests. The author used AI assistance (Anthropic's Claude) for drafting,
analysis code, and statistical checking, in all cases under the author's
direction; the author reviewed the analyses against the raw run records and
takes responsibility for the content.
\end{ack}

\bibliographystyle{abbrvnat}
\bibliography{references}

\end{document}

%% file: derived_numbers.tex
\newcommand{\PFourUnits}{200}
\newcommand{\PFourAttributedSpend}{72.72}
\newcommand{\PFourAcceptedKZero}{68}
\newcommand{\PFourAcceptedKOne}{25}
\newcommand{\PFourAcceptedTail}{26}

\newcommand{\PFourSpendKOne}{10.79}
\newcommand{\PFourSpendTail}{48.45}

\newcommand{\PFourCostPerAccKOne}{0.43}
\newcommand{\PFourCostPerAccTail}{1.86}
\newcommand{\PFourTailPriceMultiple}{4.3}

\newcommand{\PFourCumAcceptKOnePct}{46.5}

\newcommand{\PFourHazardKZero}{34.0}
\newcommand{\PFourHazardKOne}{18.9}
\newcommand{\PFourHazardKTwo}{7.5}
\newcommand{\PFourHazardMaxFromFour}{4.3}
\newcommand{\PFourNeverVerified}{81}
\newcommand{\PFourNeverVerifiedPct}{40.5}
\newcommand{\PFourNeverVerifiedSpend}{56.07}
\newcommand{\PFourNeverVerifiedSpendPct}{77.1}
\newcommand{\PFourCapped}{78}
\newcommand{\PFourCappedSpend}{55.34}
\newcommand{\PFourAttempts}{9}

%% file: manuscript_numbers.tex
\newcommand{\AcceptedN}{213}
\newcommand{\CompletedN}{612}
\newcommand{\AcceptedOwnSpend}{19.88}
\newcommand{\AcceptedOwnCostPerAcc}{0.093}
\newcommand{\CompletedAttrSpend}{91.99}
\newcommand{\CostPerAccAttr}{0.43}
\newcommand{\RecordedSpend}{133.23}
\newcommand{\CostPerAccRecorded}{0.63}

\newcommand{\PFourKOneShareOfGain}{49}
\newcommand{\SynDafnyFail}{51}
\newcommand{\FailDafnyN}{83}
\newcommand{\SynLeanFail}{38}
\newcommand{\FailLeanN}{110}
\newcommand{\SynVerusFail}{46}
\newcommand{\FailVerusN}{129}
\newcommand{\FinalFailuresNoDesc}{322}
\newcommand{\SynPooledFail}{135}
\newcommand{\SynPooledFailPct}{41.9}
\newcommand{\NoDescFail}{77}
\newcommand{\LeanNoDescFail}{42}
\newcommand{\LeanSynFail}{38}
\newcommand{\SynDafnyRecPct}{19.8}
\newcommand{\SemDafnyRecPct}{45.0}

\newcommand{\SynLeanRecPct}{14.8}
\newcommand{\SemLeanRecPct}{23.0}

\newcommand{\SynVerusRecPct}{7.8}
\newcommand{\SemVerusRecPct}{22.4}

\newcommand{\SynHits}{318}
\newcommand{\SynHitsRec}{44}
\newcommand{\SynHitsRecPct}{13.8}
\newcommand{\SynUnits}{86}
\newcommand{\SynUnitsRec}{25}
\newcommand{\SynUnitsRecPct}{29.1}
\newcommand{\RepairRounds}{754}
\newcommand{\VerusSynHits}{142}
\newcommand{\VerusSynRec}{8}
\newcommand{\VerusSynRecPct}{5.6}
\newcommand{\VerusSynNextCall}{0}
\newcommand{\PZeroViewMaxGapPP}{3.5}
\newcommand{\NoDescUnits}{77}
\newcommand{\NoDescTasks}{11}
\newcommand{\DispatchedUnits}{535}

\newcommand{\SonnetUninvoiced}{12}
\newcommand{\SonnetIntroIn}{2}
\newcommand{\SonnetIntroOut}{10}
\newcommand{\PairedCPARatioInvoiced}{1.9}
\newcommand{\SonnetInvoicedDiscountPct}{33}
\newcommand{\PairedN}{6}
\newcommand{\ListPriceRatio}{1.7}
\newcommand{\OpusPairedUnitCost}{0.97}
\newcommand{\SonnetPairedUnitCost}{0.91}
\newcommand{\PairedUnitGapPct}{7}
\newcommand{\OpusPairedAcc}{6}
\newcommand{\SonnetPairedAcc}{2}
\newcommand{\OpusPairedCPA}{0.97}
\newcommand{\SonnetPairedCPA}{2.73}
\newcommand{\PairedCPARatio}{2.8}
\newcommand{\OpusPairedAttempts}{3.0}
\newcommand{\SonnetPairedAttempts}{7.3}

\newcommand{\RatioReplicatesUsed}{8{,}939}

\newcommand{\BootstrapB}{10{,}000}
\newcommand{\LeanPFourPct}{50.8}
\newcommand{\LeanPFourImputedPct}{45.7}
\newcommand{\LeanPFourAcc}{32}
\newcommand{\LeanPFourN}{63}

\newcommand{\LeanPFourLost}{7}
\newcommand{\FlashVisiblePct}{0.24}
\newcommand{\FlashFactor}{411}
\newcommand{\GptFiveFiveFactor}{7}